\documentclass[aps,prb,reprint,nofootinbib,floatfix]{revtex4-2}

\usepackage[utf8]{inputenc}
\usepackage[T1]{fontenc}
\usepackage{amsmath,amssymb}
\usepackage{graphicx}
\usepackage{bm}
\usepackage{hyperref}
\usepackage{capt-of}
\usepackage{float}
\usepackage{placeins}
\graphicspath{{./}}

\begin{document}

\title{Gapped surface Hall pump in coupled axion insulators}
\author{Bryan Leung}
\email{bryleu@gmail.com}
\affiliation{Spotify, New York, New York 10007, USA}
\date{\today}

\begin{abstract}
We study a gapped surface Hall pump as a surface-resolved
signature of topological magnetoelectric response in coupled axion insulators. 
Two oppositely driven half-space axion insulators are coupled at their surfaces, where
hybridization gaps the counter-flowing boundary spectral flow. 
Although the total bulk second Chern number of the coupled
axion pumps vanishes, the relative boundary Chern invariant
$\widetilde{\mathrm{Ch}}_1=1$ characterizes surface Hall pumping through the gapped 
interface over a cycle. Local magnetic fluxes dictate the flow of the chiral magnetic
subbands, routing the transported Hall state between the two systems. We
construct the real-space surface-resolved relative Chern number 
for the pumped system and define the relative Chern polarization as the difference 
between the system-resolved pumped Chern contributions. Our calculations demonstrate the
quantization of the gapped surface Hall pump and its robustness against magnetic flux. 
\end{abstract}

\maketitle

\section{Introduction}

The topological magnetoelectric response of a three-dimensional (3D)
insulator is characterized by the axion angle $\theta$ modulo
$2\pi$~\cite{Qi2008,Essin2009}. For an axion insulator,
$\theta=\pi$, a magnetic gapped surface supports a
half-quantized anomalous Hall effect~\cite{Mong2010,Varnava2018}.
The effects of magnetic disorder on the surface Hall response have been
studied theoretically~\cite{Nomura2011,Gu2021}.
Magnetic topological insulators exhibit compensating surface Hall responses
and integer quantum Hall criticality
~\cite{Mogi2017,Xiao2018,Li2021,Wu2020,Deng2023}. Because a zero total Hall
plateau alone does not establish an axion insulator
~\cite{Fijalkowski2021}, surface-resolved probes are essential.
Experimental measurements have advanced to probe individual surface Hall responses, 
providing complementary evidence for half-quantized
surface Hall conductance~\cite{Xu2016,Wu2016,Mogi2022,Gao2021,Hu2026}.
These developments provide the theoretical framework and substantial evidence
for the surface response of static axion insulators.

For a gapped adiabatic family of Hamiltonians, a cycle can return the bulk
Hamiltonian to itself while changing
the axion angle by $\Delta\theta=2\pi\mathrm{Ch}_2$, corresponding to a
topological magnetoelectric response
$\Delta\alpha=(e^2/h)\mathrm{Ch}_2$. The noncommutative second
Chern number $\mathrm{Ch}_2$ remains quantized under disorder
provided the spectral gap remains open
~\cite{LeungProdan2013,ProdanLeungBellissard2013}. The fate of axion
pumping under strong disorder was addressed recently, providing direct
numerical evidence that $\mathrm{Ch}_2$ remains quantized in the
mobility-gap regime~\cite{LeungAxionPump}. This pump is the 3D
analogue of a Thouless pump~\cite{Thouless1983}, in which the bulk
Hamiltonian returns to itself while an integer quantum Hall state is
pumped through the boundary response. In a bounded sample, this
process appears as a transfer of
layer-resolved Chern number between surfaces
~\cite{LeungProdan2020,Olsen2017,Olsen2020}. Its direct surface interpretation is
subtle because requiring the surface Hamiltonian to return after a cycle
enforces the surface Hall states passing through boundary gap closings. 
Although the bulk pump remains gapped, the surface Hall response 
loses the spectral gap required for a globally gapped
adiabatic description of its surface Hall state.

The bulk--boundary formalism and dichotomic topological pump mechanism developed in
Ref.~\cite{LeungProdan2020} provide a mechanism for
overcoming this boundary obstruction: counter-flowing boundary spectral
flows of opposite pumps can be coupled and hybridized into a gapped
boundary channel for the quantized surface Hall pumping.
This mechanism was demonstrated for quantized charge transfer in coupled 
one-dimensional (1D) Rice--Mele chains~\cite{LeungProdan2023}. Here we 
extend the mechanism to the two-dimensional surfaces of 3D
pumped axion insulators and show that it produces a gapped quantized surface Hall pump.
We couple the surfaces of two oppositely driven half-space axion
insulators, illustrated in Fig.~\ref{fig:coupled-pump-schematic}(a), using the
3D bilayer Haldane model~\cite{Olsen2017}. Their bulk second Chern numbers,
$\mathrm{Ch}_2(P_A)=-1$ and $\mathrm{Ch}_2(P_B)=+1$, cancel, hence removing the
obstruction to gap the coupled system globally. The surface coupling hybridizes 
the counter-flowing surface
states into a gapped interface that carries this pumped Hall
quantum, characterized by the relative boundary Chern number $\widetilde{\mathrm{Ch}}_1=1$ defined over one cycle.
Local magnetic flux can further resolve this channel into magnetic
subbands whose hybridization determines which insulator receives the pumped
surface Hall quantum after the cycle. Reversing the magnetic flux reverses this routing without
changing the relative boundary Chern number. For example, synthetic gauge fields
can implement the required Peierls phases without reversing a real
magnetic field across the interface
~\cite{Aidelsburger2013,Miyake2013,An2017}.  
Equivalently in Fig.~\ref{fig:coupled-pump-schematic}(b), 
folding one half-space insulator across the interface gives a doubled 3D half-space
insulator whose bulks remain decoupled while their boundaries
are coupled. 

We construct the real-space surface-resolved relative Chern number, which
characterizes the gapped surface Hall pump, and show that it is quantized and robust against
coupling deformation and magnetic flux. This allows us to follow the
complete sequence from gapping the counter-flowing surface spectral
flow to transport of pumped Hall states to
its magnetic flux routed surface Hall transitions. To measure the routing after a complete
cycle, we define the
relative Chern polarization $\widetilde{\mathcal P}_C$ as the difference between the
system-resolved pumped Chern contributions. While the interface gap
remains open, the surface-resolved relative Chern number remains quantized at
$\widetilde{\mathrm{Ch}}_1=1$, and its magnetic flux directed allocation measured by $\widetilde{\mathcal P}_C$ 
remains stable. We evaluate the
surface-resolved relative Chern number and relative Chern polarization in
finite coupled slabs using the noncommutative and kernel polynomial method (KPM)
implementation detailed in Appendix~\ref{app:numerical}
~\cite{LeungAxionPump,ProdanComputationalNCG,Weisse2006KPM}.
Our calculations show that the surface-resolved relative Chern number remains quantized 
under surface coupling deformations and magnetic fluxes. While the quantization is fixed by topology, 
the relative Chern polarization measures the distribution of pumped surface Hall states between the two 
axion insulators.

\section{Coupled axion pumps and boundary spectral flow}

\subsection{Model Hamiltonian}
\label{sec:coupled-half-space}
\begin{figure}[!t]
      \centering
      \includegraphics[width=0.7\columnwidth]{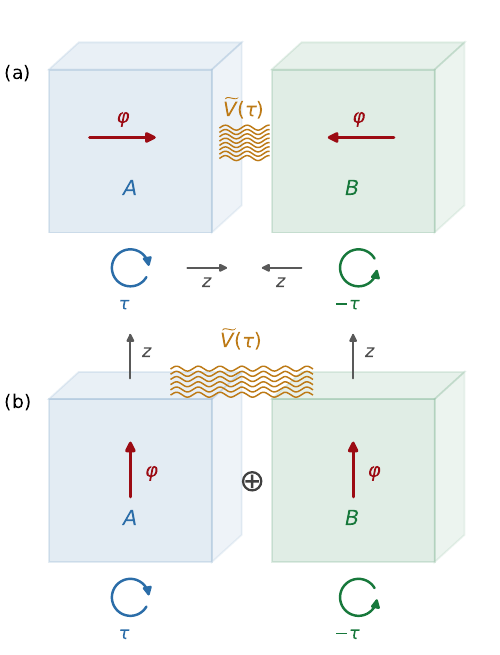}
      \caption{\label{fig:coupled-pump-schematic}
      Coupled half-space axion pumps. (a) Insulators~$A$ (blue) and~$B$ (green)
      are driven in opposite directions, $\tau$ and $-\tau$, and coupled at
      their physical interface by $\widetilde V(\tau)$. Red arrows indicate the
      local magnetic fluxes $\varphi$. (b) Equivalent representation as a doubled 
      half-space axion insulator.}
\end{figure}

We consider half-space insulators~$A$ and~$B$, defined on
$\mathbb Z^2\times\mathbb N$ and coupled through their top boundary layers, as illustrated
in Fig.~\ref{fig:coupled-pump-schematic}. Initially, insulator~$A$ is half-filled
while insulator~$B$ is empty, and the two insulators are
decoupled at the beginning and end of the cycle. We parameterize one pump
cycle by $\tau=t/T\in[0,1]$, where $t$ is physical time and $T$ is the
cycle period. At the interface, a generic surface coupling $\widetilde V(\tau)$
hybridizes the counter-flowing boundary states and opens a gap during the cycle.

Our coupled half-space model Hamiltonian is given by~\cite{LeungProdan2020}
\begin{equation}
 \widehat{\boldsymbol H}(\tau)=
 \begin{pmatrix}
 \widehat H_A(\tau) & \widetilde V(\tau)\\
 \widetilde V(\tau)^\dagger & \widehat H_B(\tau)
 \end{pmatrix},
 \label{eq:doubled-hamiltonian}
\end{equation}
where the diagonal blocks describe the two half-space insulators, and the
off-diagonal block couples only their surfaces.
We use boldface to denote doubled system operators, hats to denote
half-space operators, and a tilde to denote boundary operators.
Each half-space insulator is a 3D stack of bilayer Haldane model~\cite{Olsen2017},
given by
\begin{align}
 \widehat H(\tau)
={}&t_1\sum_{\langle i,j\rangle}
e^{iA_{ij}}c_{p,i}^\dagger c_{p,j}
+t_2\sum_{\langle\!\langle i,j\rangle\!\rangle}
i s_i\nu_{ij}e^{iA_{ij}}c_{p,i}^\dagger c_{p,j}   
\notag\\
&+\frac{\Delta(\tau)}{2}
\sum_i s_i\sigma_i c_{p,i}^\dagger c_{p,i}
+t_{3,p}(\tau)\sum_{\langle i,j\rangle}
\sigma_i c_{p,i}^\dagger c_{p+1,j}
\notag\\
&+\mathrm{h.c.},
\label{eq:bilayer-hamiltonian}
\end{align}
where $p$ is implicitly summed over all layers in the half-space,
odd and even $p$ label intrabilayer and interbilayer bonds, and $i,j$ label sites within a layer. 
For the stack of bilayer models, each slab of depth $N_z$ contains $N_z = 2p$ layers.
The symbols $\langle i,j\rangle$ and
$\langle\!\langle i,j\rangle\!\rangle$ include one orientation of
each in-plane nearest- and next-nearest-neighbor bond,
$\nu_{ij}=\pm1$ is the Haldane chirality, and
$\sigma_i=\pm1$ labels the two sublattices. The parameters are
\begin{align}
 t_1&=-4t_2,\nonumber\\
 \frac{\Delta(\tau)}{t_2}
 &=3\sqrt3+2\cos(2\pi\tau),\nonumber\\
 t_{3,p}(\tau)
 &=\left[1+(-1)^{p-1}\gamma\sin(2\pi\tau)\right]t_2,
 \label{eq:lattice-parameters}
\end{align}
chosen to reproduce the nontrivial axion-pump cycle with $\Delta\theta=-2\pi$ studied in
Refs.~\cite{Olsen2017,LeungAxionPump}, with
$\gamma=0.4$ and $t_2=1$. The insulating loop of the pump is an ellipse on $(\Delta (\tau),t_{3,p})$ 
with the gapless point at the center. In addition, a magnetic flux is applied 
to both insulators through the Landau-gauge Peierls phase
\begin{equation}
 e^{iA_{ij}}
 =\exp\!\left[i\pi\varphi(2x_i+d_x)d_y\right],
 \qquad \mathbf d=\mathbf x_j-\mathbf x_i,
 \label{eq:peierls}
\end{equation}
where $x_i$ is the first tangential component of $\mathbf x_i$, while
$d_x$ and $d_y$ are the tangential components of $\mathbf d$.

The two blocks are driven in opposite directions,
\begin{equation}
 \widehat H_A(\tau)=\widehat H(\tau),\qquad
 \widehat H_B(\tau)=\widehat H(-\tau),
 \label{eq:pump-blocks}
\end{equation}
where $\tau\in[0,1]$. A generic surface-to-surface potential can gap the coupled surfaces of
insulators~$A$ and~$B$ through proximity hybridization. For our study, we
choose the interface coupling
\begin{equation}
 \widetilde V(\tau)=\lambda\,\sin^2(\pi\tau)
 \chi_{\partial}
 \otimes\sigma_z^{(\mathrm{sub})},
 \label{eq:surface-coupling}
\end{equation}
where the projector $\chi_{\partial}$ selects the interface layers,
and $\sigma_z^{(\mathrm{sub})}=\operatorname{diag}(1,-1)$ acts within the
two sublattices of each surface. For our calculations, we apply a phase shift 
to the two axion pumps, $\widehat H_A(\tau+1/4)$ and $\widehat H_B(\tau-1/4)$, 
such that the uncoupled surface gap closings coincide at $\tau=0.5$, where 
the interface coupling is maximal. Throughout, we set $e=h=1$.

\subsection{Coupled axion pumps and boundary spectral flow}

Here we provide the physical picture of our coupled axion pumping mechanism 
illustrated in Fig.~\ref{fig:coupled-pump-schematic}. 
Our coupled axion pump model $\widehat{\boldsymbol H}(\tau)$ from Eq.~\eqref{eq:doubled-hamiltonian} 
consists of two oppositely driven half-space $3$D bilayer Haldane models 
$\widehat{H}(\tau)$. At $\tau=0$, the original $3$D bilayer Haldane model Eq.~\eqref{eq:bilayer-hamiltonian} 
consists of stacked topologically trivial layers. During the first half of the pump, 
the staggered potential $\Delta(\tau)$ drives a topological transition for the 
neighboring layers with opposite first Chern numbers $\mathrm{Ch}_1=1$ and $\mathrm{Ch}_1=-1$. 
The alternating modulation of intrabilayer and interbilayer couplings $t_{3,p}(\tau)$ then 
transfers the Chern numbers within each bilayer while keeping a finite bulk gap. In the 
second half of the pump, the alternating modulation of $t_{3,p}(\tau)$ continues to drive 
the $\mathrm{Ch}_1$ exchange between the neighboring bilayers, and the Hamiltonian returns 
to itself at $\tau=1$. The cycle realizes a quantized pumping of $\mathrm{Ch}_1$ along 
the stacking direction $z$, and the bulk axion pump is characterized by the second Chern 
number $\mathrm{Ch}_2$. At the open boundary in the $z$ direction, the surface bilayer has no 
neighboring bilayer to exchange $\mathrm{Ch}_1$ with, and the surface spectral gap has 
to close during the pump, inducing spectral flow. The two oppositely pumped axion insulators 
therefore provide counterpropagating spectral flow, and the surface-to-surface coupling from 
Eq.~\eqref{eq:surface-coupling} can gap the surface states. 

\begin{figure}[!t]
\centering
\includegraphics[width=\columnwidth]{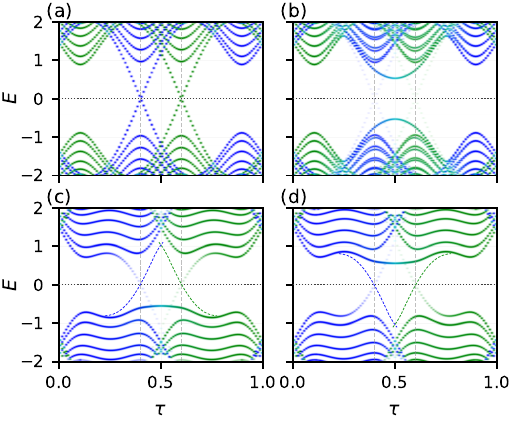}
\caption{\label{fig:spectral-flow}
Surface spectral flow over one pump cycle for $L=9$ and
$N_\tau=100$. Panels~(a) and~(b) show uncoupled and coupled zero magnetic flux
spectra, while panels~(c) and~(d)
show coupled spectra at $\varphi=\pm1/9$. Coupled spectra use $\lambda=2$.
Blue and green indicate states from insulator~$A$ and insulator~$B$, respectively. 
Dashed curves show the uncoupled boundary flows.}
\end{figure}

The spectra in Fig.~\ref{fig:spectral-flow} show how interface
hybridization gaps the counter-flowing surface states, while local
magnetic flux dictates their chiral magnetic subband flow and hybridization
that route the transported surface Hall states.
At zero magnetic flux, the additional phase shift $\tau\to\tau+0.1$ separates the
otherwise coincident surface crossings of insulators $A$ and $B$, making
the individual surface gap closings and their hybridization more
transparent.  Unless stated otherwise, all zero magnetic flux
calculations use this shift.  The faint surface states crossing $E_F$ in
panel~(b) originate from the uncoupled remote surfaces of the finite
slabs.  These remote surfaces are taken to infinity in the half-space limit
and therefore do not close the physical interface gap.
In the uncoupled zero magnetic flux panel~(a), the half-space insulators contribute boundary
crossings near $\tau\simeq0.4$ from insulator~$A$ and
$\tau\simeq0.6$ from insulator~$B$. The pumped surface states in the gapped interface
are the bulk--boundary correspondence of the nontrivial axion pump.

In the coupled finite magnetic flux panels~(c) and~(d), the local magnetic flux
reorganizes the pumped surface states into magnetic subbands that carry the
spectral flow.
The dashed uncoupled chiral magnetic subbands are added to illustrate the underlying
spectral flow and show how surface coupling hybridizes the surface states
through the avoided crossings. For $\varphi=+1/9$, the $A$
surface state rises through $E_F$ while the $B$ surface state falls through
it. With coupling, the surface Hall states therefore are transported from system A 
to system B through the hybridization channel. 
For $\varphi=-1/9$, the chiral flows reverse, and the pumped surface Hall state 
lands back on the surface of system~$A$ after the cycle. Therefore, the direction of 
the magnetic flux changes the hybridization, routing the transported surface Hall state 
between insulators~$A$ and~$B$.

\section{Boundary topology of gapped surface Hall pump}
\label{sec:topological-invariant}

\subsection{Bulk--boundary correspondence for axion pumping}

The bulk axion pump is characterized by
\begin{equation}
 \Delta\theta=2\pi\mathrm{Ch}_2(P),
 \label{eq:second-chern}
\end{equation}
where $P(\tau)$ is the bulk Fermi projection and $\mathrm{Ch}_2$ is the
noncommutative second Chern number defined over the three spatial
coordinates and pump parameter
$(x,y,z,t)$. The second Chern number is well defined for moderate
disorder and arbitrary magnetic flux
~\cite{LeungProdan2013,ProdanLeungBellissard2013}.
The bulk--boundary correspondence for the quantized magnetoelectric
effect is formulated using two connecting maps between the $K$-theories
of the bulk and boundary algebras~\cite{LeungProdan2020}. The exponential map
characterizes the surface spectral flow during an adiabatic cycle and gives
\begin{equation}
 \frac{\Delta\theta}{2\pi}
 =\partial_{\phi_{12}}\mathrm{Ch}_{\{0,3\}}(P)
 =-\partial_{\phi_{12}}\mathrm{Sf}
 (\widehat H,G).
 \label{eq:bulk-boundary}
\end{equation}
In the presence of a perpendicular magnetic flux, the generalized
St\v{r}eda relation,
$\mathrm{Ch}_2(P)=\partial_{\phi_{12}}\mathrm{Ch}_{\{0,3\}}(P)$, 
identifies the magnetic flux derivative of the
polarization charge pumped along $z$ per cycle with
$\mathrm{Ch}_2$~\cite{Streda1982,ProdanSchulzBaldes}. The bulk--boundary
correspondence $ \partial_{\phi_{12}}\mathrm{Sf}(\widehat H,G)=-\partial_{\phi_{12}}\mathrm{Ch}_{\{0,3\}}(P)$ 
expresses the response as chiral spectral flow of the surface magnetic subbands,
realizing a quantized surface Hall pump~\cite{LeungProdan2020}.
The bulk correspondence under strong disorder was analyzed by evaluating
the second Chern number $\mathrm{Ch}_2$ and the St\v{r}eda--Hall response
$\partial_{\phi_{12}}\mathrm{Ch}_{\{0,3\}}(P)$ for the bulk
lattice model corresponding to
Eq.~\eqref{eq:bilayer-hamiltonian}~\cite{LeungAxionPump}.
Here we address the complementary boundary question using the index map:
how this surface Hall response is transported when two opposite axion
pumps are coupled at their surfaces.

For the two coupled half-space insulators, we choose opposite axion pumps,
\begin{align}
 \Delta\theta^A
 &=2\pi\mathrm{Ch}_2(P_A)=-2\pi,\label{eq:delta-theta-A}\\
 \Delta\theta^B
 &=2\pi\mathrm{Ch}_2(P_B)=+2\pi,\label{eq:delta-theta-B}
\end{align}
where $P_A(\tau)$ and $P_B(\tau)$ are the corresponding bulk Fermi
projections.
Because the two pumps have opposite second Chern numbers, the total
second Chern number of the doubled bulk projection
$\boldsymbol P(\tau)=P_A(\tau)\oplus P_B(\tau)$ vanishes.
For our setup with half-space insulator~$A$ half-filled
and half-space insulator~$B$ empty initially,
the bulk--boundary correspondence for the pump is
\begin{equation}
 \widetilde{\mathrm{Ch}}_1
 ([\widehat{\boldsymbol P}:\widehat{\boldsymbol Q}])
 =\Delta\sigma_H
 =-\frac{\Delta\theta^A}{2\pi}
 =1,
 \label{eq:axion-hall}
\end{equation}
where $\widetilde{\mathrm{Ch}}_1$ is the boundary Chern invariant, the
relative boundary class $[\widehat{\boldsymbol P}:\widehat{\boldsymbol Q}]$
comparing the initial projection
$\widehat{\boldsymbol Q}$ onto the system $\widehat{\boldsymbol H}(\tau)$ 
with its final projection $\widehat{\boldsymbol P}$ after
geometric transport through one cycle, as detailed in the next subsection.
Thus $\Delta\sigma_H$ is the pumped surface Hall quantum obtained by
comparing the initial and final projections of the coupled pumps.
The relative boundary Chern invariant is independent of the interface
coupling, provided coupled surfaces remain gapped throughout the cycle~\cite{LeungProdan2020}.
Equation~\eqref{eq:axion-hall}
then says that one unit of boundary Hall state is pumped through the
gapped boundary, hence we refer to this as a gapped surface Hall pump.

\subsection{Geometric transport and the relative boundary Chern number}
\label{sec:relative-class}

The relative boundary Chern number for the
relative boundary class $[\widehat{\boldsymbol P}:\widehat{\boldsymbol Q}]$ is defined by 
the monodromy of the occupied projection under geometric transport~\cite{LeungProdan2020}. 
Let $\widehat{\boldsymbol q}(\tau)$ be the Fermi projection of the smooth,
periodic half-space Hamiltonian $\widehat{\boldsymbol H}(\tau)$, and
write $\widehat{\boldsymbol q}_0=\widehat{\boldsymbol q}(0)$. The
physical interface gap at $E_F=0$ ensures that
$\widehat{\boldsymbol q}(\tau)$ forms a smooth closed cycle.

The Kato evolution is defined by~\cite{Kato1950}
\begin{equation}
\partial_\tau \widehat{\boldsymbol U}(\tau)
=[\partial_\tau\widehat{\boldsymbol q}(\tau),\widehat{\boldsymbol q}(\tau)]
\widehat{\boldsymbol U}(\tau),
 \qquad \widehat{\boldsymbol U}(0)=\mathbf{1},
 \label{eq:kato-transport}
\end{equation}
and intertwines the Fermi projections
$\widehat{\boldsymbol q}(\tau)=
\widehat{\boldsymbol U}(\tau)\widehat{\boldsymbol q}_0
\widehat{\boldsymbol U}(\tau)^\dagger$. 
The initial projection and its geometrically transported final
projection are
\begin{align}
 \widehat{\boldsymbol Q}
 &=\widehat{\boldsymbol q}_0 \boldsymbol e,\nonumber\\
 \widehat{\boldsymbol P}
 &=\widehat{\boldsymbol U}(1)\widehat{\boldsymbol Q}
 \widehat{\boldsymbol U}(1)^\dagger,
 \label{eq:kato-projections}
\end{align}
where $\boldsymbol e=\operatorname{diag}(1,0)$, and
\begin{equation}
\widehat{\boldsymbol{\mathcal U}} 
=\widehat{\boldsymbol{U}}(1)\widehat{\boldsymbol q}_0 -\widehat{\boldsymbol q}_0 +\mathbf{1}
\label{eq:monodromy}
\end{equation}
is the unitary operator that transports the initially occupied states $\widehat{\boldsymbol Q}$ 
over a cycle and leaves the unoccupied states $\mathbf{1}-\widehat{\boldsymbol q}_0$ unchanged. 
Because the coupling vanishes at $\tau=0$ and $1$, $[\widehat{\boldsymbol q}_0,\boldsymbol e]=0$ 
and $\widehat{\boldsymbol Q}$ is the occupied projection of insulator~$A$.
Thus $\widehat{\boldsymbol Q}$ represents the initial preparation described
above. Hence the two projections
have the same bulk image and the difference
\begin{equation}
 \widetilde{\boldsymbol\Pi}_\Delta
 =\widehat{\boldsymbol P}-\widehat{\boldsymbol Q}\in J,
 \label{eq:relative-boundary-difference}
\end{equation}
where $J$ is the boundary ideal. The pair therefore defines the K-theoretic class
$[\widehat{\boldsymbol P}:\widehat{\boldsymbol Q}] \in K_0(J)$ characterizing the relative
topology in occupied states after one cycle, as detailed in
Appendix~\ref{app:geometric-boundary}.

The full Kato transported projection for the coupled system after
one cycle is given by
\begin{equation}
 \widehat{\boldsymbol\Pi}
 :=\widehat{\boldsymbol{\mathcal U}}
   \boldsymbol e\widehat{\boldsymbol{\mathcal U}}^\dagger
 =\boldsymbol e+\widetilde{\boldsymbol\Pi}_\Delta,
 \label{eq:kato-transported-projection}
\end{equation}
and the relative boundary Chern number is then defined as~\cite{LeungProdan2020}
\begin{equation}
 \begin{aligned}
&\widetilde{\mathrm{Ch}}_1
 ([\widehat{\boldsymbol P}:\widehat{\boldsymbol Q}])\\
 &\quad=2\pi i\,\widetilde{\mathcal T}\!\left(
 \widehat{\boldsymbol\Pi}
 \bigl[i[\widehat{\boldsymbol\Pi},X_1],
 i[\widehat{\boldsymbol\Pi},X_2]\bigr]\right)\\
 &\quad=2\pi i\,\widetilde{\mathcal T}
 \!\left((\boldsymbol e+\widetilde{\boldsymbol\Pi}_\Delta)
 \bigl[i[\widetilde{\boldsymbol\Pi}_\Delta,X_1],i[\widetilde{\boldsymbol\Pi}_\Delta,X_2]\bigr]\right),
 \end{aligned}
 \label{eq:hall-layer-invariant}
\end{equation}
where $\widetilde{\mathcal T}$ is the boundary trace over the
system index, the normal and tangential coordinates, with $X_1,X_2$
the tangential position operators.

The relative boundary Chern number is well
defined and remains quantized under disorder and arbitrary
magnetic flux, provided the physical interface gap remains
open. The relative Chern number can be expressed in terms of surface
trace per unit area
\begin{equation}
\begin{aligned}
&\widetilde{\mathrm{Ch}}_1
([\widehat{\boldsymbol P}:\widehat{\boldsymbol Q}])\\
&\quad= \frac{2\pi i}{|A|}
\operatorname{Tr}\langle {\boldsymbol x},z| \widehat{\boldsymbol\Pi}
\bigl[ i[\widetilde{\boldsymbol\Pi}_{\Delta},X_1],
i[\widetilde{\boldsymbol\Pi}_{\Delta},X_2]  \bigr]
|{\boldsymbol x},z \rangle.
\end{aligned}
\label{eq:surface-trace-chern}
\end{equation}
where ${\boldsymbol x}=(x_1,x_2) \in A$ denotes the tangential lattice sites and $z\in\mathbb N_0$ 
the layers perpendicular to the surface. For homogeneous disorder, tangential
covariance identifies its tangential trace per unit area
with the disorder-averaged local orbital trace at a reference surface
cell. Because insulator~$A$ has $\mathrm{Ch}_2(P_A)=-1$, the bulk--boundary
connecting map gives
$\widetilde{\mathrm{Ch}}_1([\widehat{\boldsymbol P}:\widehat{\boldsymbol Q}])
=-\mathrm{Ch}_2(P_A)=1$. We interpret the
relative boundary invariant $\widetilde{\mathrm{Ch}}_1$ as the quantized surface Hall
response at the gapped boundary.

\subsection{Surface-resolved relative Chern number}

In this section, we derive the finite-system surface-resolved relative Chern number
\begin{equation}
 \widetilde{\mathrm{Ch}}_{1}^{(L,d)}
 =\frac{2\pi i}{L^2}
 \operatorname{Tr}\!\left(
 \chi^{(d)} \widehat{\boldsymbol\Pi}
 \bigl[i[\widetilde{\boldsymbol\Pi}_\Delta,X_1],
       i[\widetilde{\boldsymbol\Pi}_\Delta,X_2]\bigr]
\right),
 \label{eq:finite-window-chern}
\end{equation}
where $\chi^{(d)}$ selects the top $d$ normal cells, and
the area-normalized finite-system formula averages over
the $L^2$ tangential cells in each sample, providing
disorder self-averaging.

Similar to the construction of the layer-resolved Chern number for static
axion insulators~\cite{Varnava2018}, we first define the system-layer-resolved pumped
relative Chern contributions
\begin{equation}
 \widetilde{\mathrm{Ch}}_{1,\mathrm s,z}^{(L)}(z)
 =\frac{2\pi i}{L^2}
 \operatorname{Tr}\!\left(\chi_{\mathrm s,z}
 \widehat{\boldsymbol\Pi}
 \bigl[i[\widetilde{\boldsymbol\Pi}_\Delta,X_1],
       i[\widetilde{\boldsymbol\Pi}_\Delta,X_2]\bigr]
       \right),
 \label{eq:layer-chern}
\end{equation}
where $\chi_{s,z}$ projects onto system $s=A,B$ and normal cell $z$ in the
finite slab. Summing over the top $d$ cells defines the system-resolved Chern contributions
\begin{align}
 \widetilde{\mathrm{Ch}}_{1,\mathrm s}^{(L,d)}
 &=\frac{2\pi i}{L^2}
 \operatorname{Tr}\!\Big(
 \chi_s^{(d)} \widehat{\boldsymbol\Pi}
 \bigl[i[\widetilde{\boldsymbol\Pi}_\Delta,X_1],
       i[\widetilde{\boldsymbol\Pi}_\Delta,X_2]\bigr]\Big),\nonumber\\
 \chi_s^{(d)}
 &=\sum_{z=0}^{d-1}\chi_{s,z},\nonumber\\
 \widetilde{\boldsymbol\Pi}_\Delta
 &=\widehat{\boldsymbol w}(1)(\widehat{\boldsymbol q}_0\boldsymbol e)\widehat{\boldsymbol w}(1)^\dagger-\widehat{\boldsymbol q}_0\boldsymbol e,
 \label{eq:kato-surface-chern}
\end{align}
where $\widehat{\boldsymbol w}(1)=\widehat{\boldsymbol U}(1)\widehat{\boldsymbol q}_0$ and
$\widehat{\boldsymbol U}(\tau)$ is determined by
Eq.~\eqref{eq:kato-transport}. These system-resolved pumped Chern contributions are components of the
relative invariant, not necessarily independently quantized. Finally
$\chi^{(d)}=\sum_{s=A,B}\chi_s^{(d)}$ gives
\begin{equation}
\widetilde{\mathrm{Ch}}_{1}^{(L,d)}
=\sum_{s=A,B}\widetilde{\mathrm{Ch}}_{1,\mathrm s}^{(L,d)},
\label{eq:surface-chern-sum}
\end{equation}
we have the finite-size surface-resolved relative Chern number in
Eq.~\eqref{eq:finite-window-chern}.

In the half-space limit, we have
\begin{equation}
 \widetilde{\mathrm{Ch}}_{1}^{(L,d)}
 \longrightarrow \widetilde{\mathrm{Ch}}_1
 =\Delta\sigma_H
 =-\frac{\Delta\theta^A}{2\pi},
 \label{eq:finite-relative-to-magnetoelectric}
\end{equation}
so the calculated quantity is a surface-resolved Hall pump 
of the magnetoelectric response. All calculations use the parameters
$L=80$, $d=3$, $N_z=6$, $N_\tau=24$ and $M=512$.
Appendix~\ref{app:finite-chern-number} details the numerical
implementation, and Appendix~\ref{app:surface-chern-convergence} verifies
convergence of the calculations with respect to $M$, $L$, $N_z$, and $d$. 
Hereafter, we suppress the finite-geometry labels $L, d$ and write
$\widetilde{\mathrm{Ch}}_{1}$, $\widetilde{\mathrm{Ch}}_{1,A}$ and 
$\widetilde{\mathrm{Ch}}_{1,B}$ in our notations.

\section{Gapped surface Hall pump}
\label{sec:gapped-hall}

\subsection{Quantized Hall pumping at the interface}

\begin{figure*}[!t]
      \centering
      \includegraphics[width=0.92\textwidth]{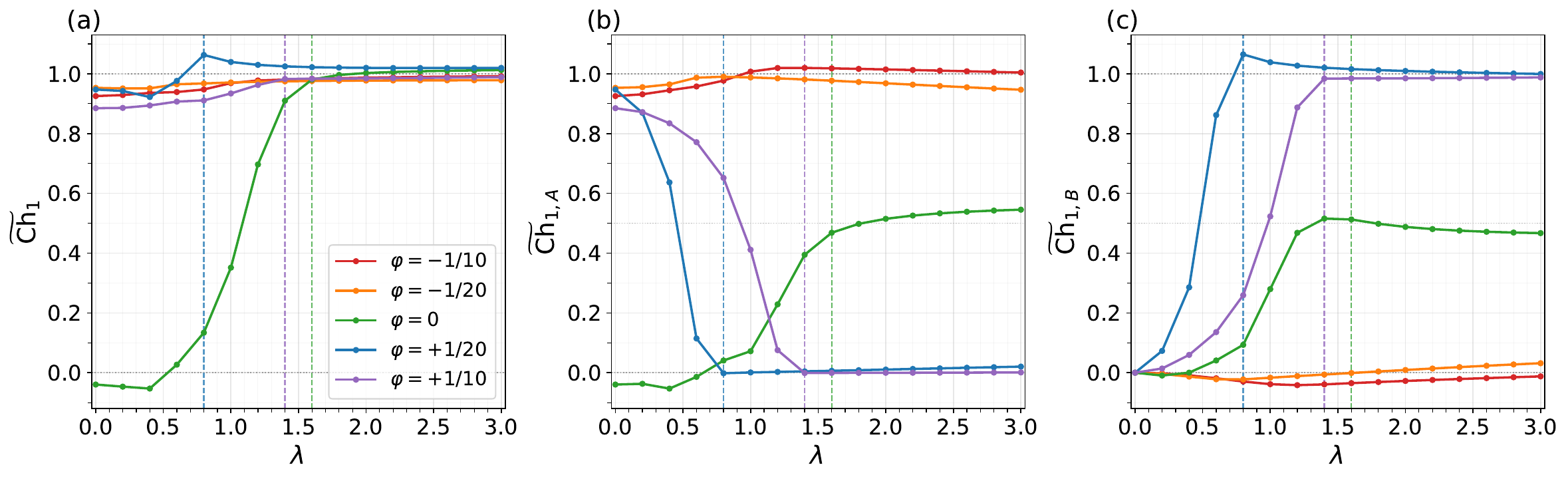}
      \caption{\label{fig:coupling-sweep}
      Surface-resolved relative Chern number $\widetilde{\mathrm{Ch}}_1$ and system-resolved pumped Chern
      contributions $\widetilde{\mathrm{Ch}}_{1,A}$ and $\widetilde{\mathrm{Ch}}_{1,B}$ versus surface coupling
      $\lambda$ at $L=80$ for
      $\varphi=-1/10,-1/20,0,+1/20,+1/10$.  Panel~(a) shows $\widetilde{\mathrm{Ch}}_1$,
      panels~(b) and~(c) show
      $\widetilde{\mathrm{Ch}}_{1,A}$ and
      $\widetilde{\mathrm{Ch}}_{1,B}$. Vertical dashed lines mark the estimated interface gap opening 
      from Fig.~\ref{fig:kpm-gap} in Appendix~\ref{app:kpm-implementation}.}
\end{figure*}

After a complete pump cycle, when the systems are decoupled, the pumped surface 
Hall quantum is characterized by the surface-resolved relative Chern number,
\begin{equation}
 \widetilde{\mathrm{Ch}}_1
 =\widetilde{\mathrm{Ch}}_{1,A}
 +\widetilde{\mathrm{Ch}}_{1,B},
 \label{eq:surface-hall-total}
\end{equation}
where $\widetilde{\mathrm{Ch}}_{1,A}$ and $\widetilde{\mathrm{Ch}}_{1,B}$ are
the system-resolved pumped Chern contributions from A and B, respectively. 
The quantization of $\widetilde{\mathrm{Ch}}_1$ is robust under gapped coupling deformations 
and arbitrary magnetic flux follows from bulk--boundary correspondence
~\cite{LeungProdan2020}.

The coupling sweep in Fig.~\ref{fig:coupling-sweep} shows how the total
surface-resolved relative Chern number and system-resolved pumped Chern
contributions develop as the interface hybridizes, and the dashed lines identify the interface 
gap opening for each magnetic flux $\varphi$. At zero magnetic flux,
$\widetilde{\mathrm{Ch}}_1$ is near zero in the uncoupled limit and
increases with $\lambda$, reaching the quantized plateau near one when
the interface gap opens at $\lambda\approx1.6$. At nonzero magnetic flux $|\varphi|=1/20$ or $1/10$, 
$\widetilde{\mathrm{Ch}}_1$ is already close to one at weak coupling, although values before the
dashed interface-gap thresholds do not represent the interface-gapped
topological response. Once the interface gap opens,
$\widetilde{\mathrm{Ch}}_1$ remains near one and stable with respect to $\lambda$.

$\widetilde{\mathrm{Ch}}_{1,A}$ and $\widetilde{\mathrm{Ch}}_{1,B}$ for various magnetic fluxes 
are shown in panels~(b) and~(c). On the interface-gapped plateau at zero
magnetic flux, the pumped Chern contribution is distributed nearly equally
between the two insulators. At nonzero magnetic flux $|\varphi|=1/20$ or $1/10$, the allocation becomes
strongly polarized according to the magnetic flux direction. Negative magnetic flux gives
$\widetilde{\mathrm{Ch}}_{1,A}\simeq1$ and
$\widetilde{\mathrm{Ch}}_{1,B}\simeq0$, whereas positive magnetic flux gives
the opposite allocation, namely $\widetilde{\mathrm{Ch}}_{1,A}\simeq0$ and
$\widetilde{\mathrm{Ch}}_{1,B}\simeq1$. This redistribution motivates the definition of relative Chern polarization,
\begin{equation}
 \widetilde{\mathcal P}_C
 =\widetilde{\mathrm{Ch}}_{1,B}
 -\widetilde{\mathrm{Ch}}_{1,A},
 \label{eq:surface-hall-polarization}
\end{equation}
which quantifies how the transported Hall state is routed between
insulators~$A$ and~$B$. On the interface-gapped plateaus,
$\widetilde{\mathcal P}_C\simeq0$ at zero magnetic flux and $|\widetilde{\mathcal P}_C|\simeq1$ for
$|\varphi|=1/20$ and $1/10$.
The relative Chern polarization is therefore a system-resolved routing
probe. The vertical dashed lines identify the interface gap opening using KPM interface DOS detailed 
in Appendix~\ref{app:numerical}. Applying the same KPM DOS construction to the periodic bulk of insulator~$A$ gives
$g_{\mathrm{bulk}}$, which remains resolved across the coupling sweep
plateau. More generally, the spectral flow picture suggests that the routing
mechanism and its direction should remain robust under gapped coupling
deformations, as supported by Fig.~\ref{fig:coupling-sweep}.

\subsection{Magnetic flux routing of surface Hall states}
\label{sec:magnetic-flux-routing}

\begin{figure}[!t]
\centering
\includegraphics[width=\columnwidth]{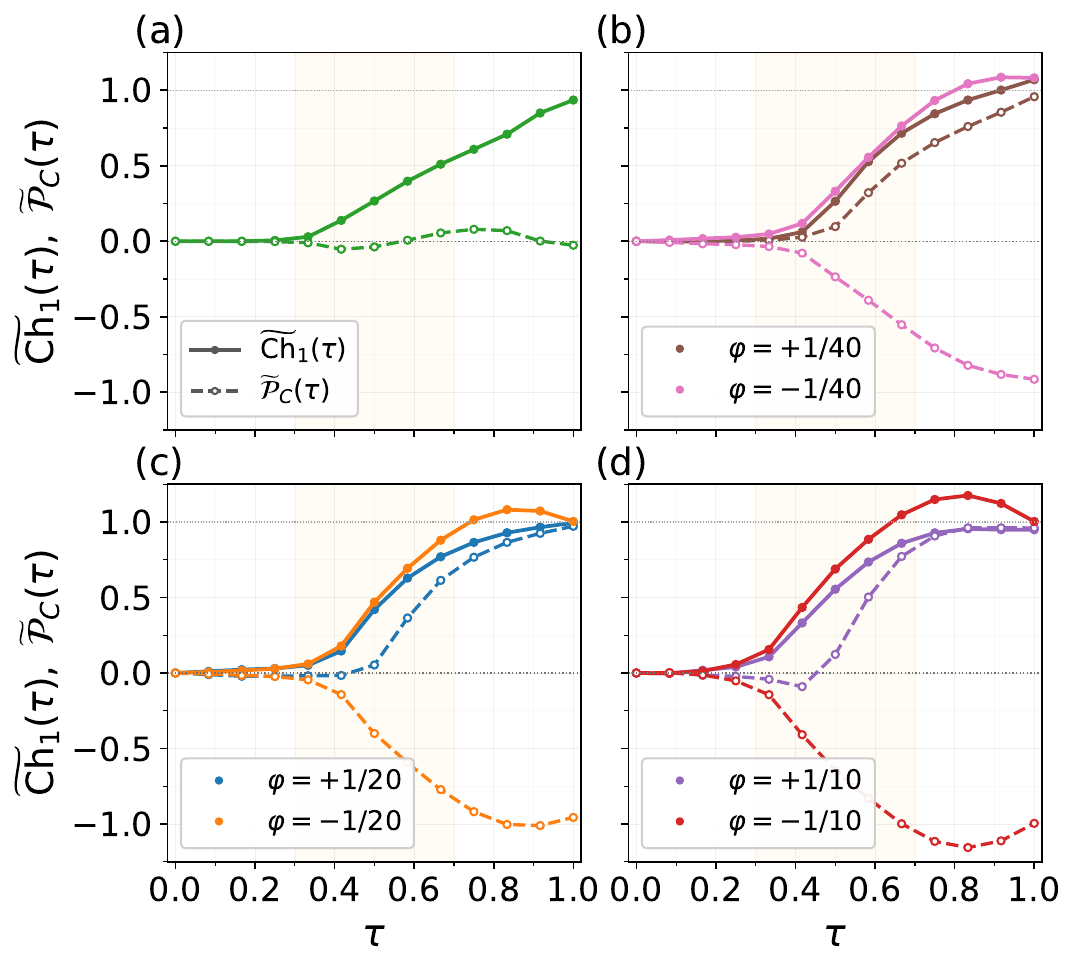}
\caption{\label{fig:chern-flow}
Cumulative pumped Chern traces $\widetilde{\mathrm{Ch}}_1(\tau)$ and
$\widetilde{\mathcal P}_C(\tau)$ at $L=80$ for $\varphi=0$ and $|\varphi|=1/40,1/20,1/10$ [panels~(a)--(d)].
Solid curves with filled markers show
$\widetilde{\mathrm{Ch}}_1(\tau)$, while dashed curves with open markers
show $\widetilde{\mathcal P}_C(\tau)$; Orange shaded region $\tau\simeq0.3$--$0.7$, where the
interface coupling $\lambda=2$ is turned on.}
\end{figure}

The pump-resolved traces $\widetilde{\mathrm{Ch}}_1(\tau)$ and
$\widetilde{\mathcal P}_C(\tau)$ show how surface Hall pumping
develops as the two surface spectra hybridize and how the sign of the
local magnetic flux controls the relative Chern polarization in Fig.~\ref{fig:chern-flow}.
They are given by
\begin{equation}
\widetilde{\mathrm{Ch}}_1(\tau)
 =\sum_{s=A,B}\widetilde{\mathrm{Ch}}_{1,s}(\tau),
\label{eq:pump-resolved-chern-total}
\end{equation}
and
\begin{equation}
\widetilde{\mathcal P}_C(\tau)
 =\widetilde{\mathrm{Ch}}_{1,B}(\tau)
-\widetilde{\mathrm{Ch}}_{1,A}(\tau),
\label{eq:pump-resolved-chern-polarization}
\end{equation}
where at $\tau=1$ they reduce to $\widetilde{\mathrm{Ch}}_{1}$ and $\widetilde{\mathcal P}_C$.

The calculations in Fig.~\ref{fig:chern-flow} is done at $\lambda=2$ where the interface gap 
is opened for the $\varphi$ considered. Before the interface coupling is fully turned on, the surface-resolved 
pumped Chern contribution remains zero. During the
shaded midpoint hybridization window at $\tau\approx0.3$--$0.7$, the counter-flowing magnetic
subbands pass through the avoided crossings with a gapped interface, shown in
Fig.~\ref{fig:spectral-flow}. At zero magnetic flux [Fig.~\ref{fig:chern-flow}(a)],
$\widetilde{\mathrm{Ch}}_1(\tau)$ grows toward the quantized value of
one at the end of cycle, while $\widetilde{\mathcal P}_C(\tau)$ remains close to
zero throughout the pump and ends near zero. This shows the symmetric routing of the surface 
pump at zero magnetic flux, and hence $\widetilde{\mathrm{Ch}}_{1,A}=\widetilde{\mathrm{Ch}}_{1,B}\simeq1/2$. 
At nonzero magnetic flux [Fig.~\ref{fig:chern-flow}(b)--(d)], $\widetilde{\mathrm{Ch}}_1(\tau)$ approaches one for
both magnetic flux directions, since the quantization is fixed by the boundary topology and is independent of the magnetic 
fluxes. On the other hand, $\widetilde{\mathcal P}_C(\tau)$ develops opposite
signs during the hybridization window and $\widetilde{\mathcal P}_C$ is polarized at the end of the cycle. The same
routing behavior persists across the three sampled nonzero magnetic flux magnitudes $|\varphi|=1/40,1/20,1/10$.

\begin{figure}[!t]
\centering
\includegraphics[width=\columnwidth]{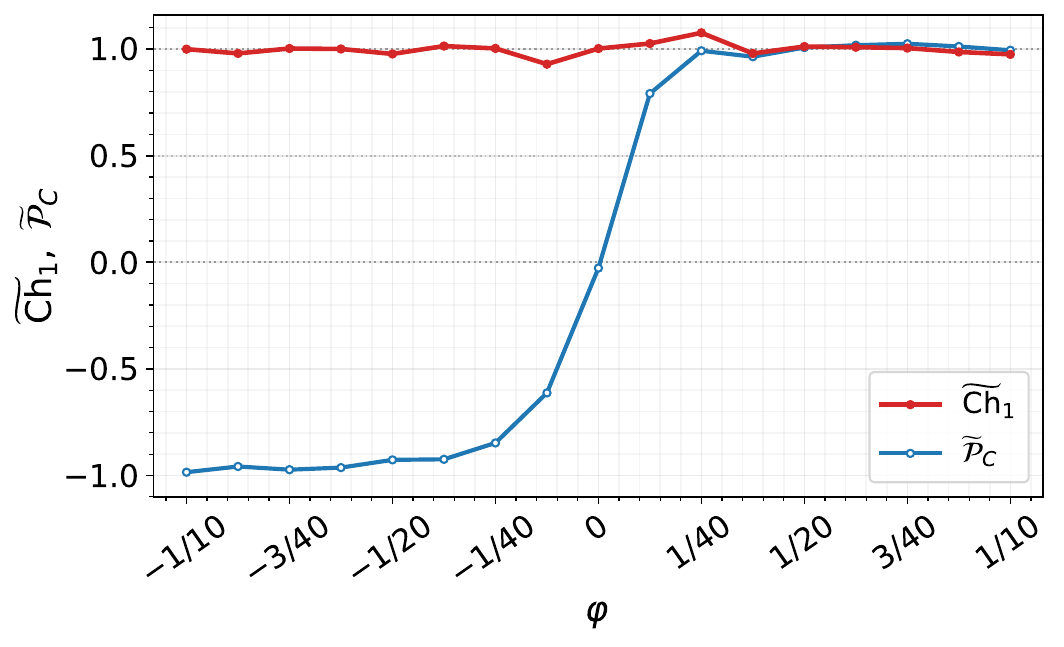}
\caption{\label{fig:flux-sweep}
Magnetic flux dependence of the surface-resolved relative Chern number $\widetilde{\mathrm{Ch}}_{1}$ 
(red curve) and relative Chern polarization $\widetilde{\mathcal P}_C$ (blue curve) 
at $L=80$ and $\lambda=2$.}
\end{figure}

Next, we compute $\widetilde{\mathrm{Ch}}_{1}$ and $\widetilde{\mathcal P}_C$ at $\lambda=2$
sweeping the magnetic flux parameter $\varphi$ between $\varphi=-1/10$ and $1/10$ in
Fig.~\ref{fig:flux-sweep}. The surface-resolved relative Chern number
remains close to the quantized value, $\widetilde{\mathrm{Ch}}_1\simeq1$, across all sampled 
magnetic fluxes and shows its robustness 
under various $\varphi$. By contrast, $\widetilde{\mathcal P}_C$ forms plateaus of opposite sign 
for positive and negative magnetic flux, with a sharp transition near zero magnetic flux. Within each
plateau, the relative Chern polarization remains stable under the variation of the 
magnetic flux. This is consistent with the physical picture of quantized surface Hall pumping with the 
magnetic flux routing of the surface Hall states in the coupled axion insulators.

\section{Conclusion}

We have demonstrated a gapped surface Hall pump in coupled axion
insulators with relative boundary Chern number
$\widetilde{\mathrm{Ch}}_1=1$, as a surface-resolved signature of
topological magnetoelectric response.
Although the total bulk second Chern numbers for the coupled axion insulators cancel, 
the surface-to-surface coupling hybridizes the two
counter-flowing surface flow states into a gapped
interface channel with a nontrivial relative boundary Chern number. The
surface-resolved relative Chern number $\widetilde{\mathrm{Ch}}_1$ measures
the total Hall quantum pumped to the interface, while the relative Chern
polarization $\widetilde{\mathcal P}_C$ resolves its surface allocation between insulators~$A$
and~$B$. Thus topology fixes how much quantum Hall states is pumped,
while magnetic subband spectral flow controls where it is routed.

We have constructed the real-space surface-resolved relative Chern number and the 
real-space relative Chern polarization for the pumped axion insulators. 
Our calculations show that $\widetilde{\mathrm{Ch}}_1$ approaches
its quantized value of one when the interface gap opens. At zero magnetic flux, the
pumped Hall quantum is distributed
nearly equally between the two insulators, whereas finite magnetic flux produces nearly
complete routing to one system. Therefore, we
show the existence of a gapped surface Hall transition on a pumped axion insulator
under magnetic flux, namely $\Delta \sigma_A=1$ when $\varphi <0$ or $\Delta \sigma_B=1$ when $\varphi >0$. 
In the doubled-axion insulator representation from Fig.~\ref{fig:coupled-pump-schematic}(b), 
we have on the gapped boundary a Hall transition $\Delta \sigma_H=\widetilde{\mathrm{Ch}}_1=1$ 
for any $\varphi$.

Recent work found that the second Chern number of a disordered axion pump
remains quantized beyond spectral-gap closure and a separation occurs between the 
second Chern number and the St\v{r}eda--Hall response in the mobility-gap regime~\cite{LeungAxionPump}. 
In the spectral-gap regime, the latter connects the bulk axion pump to its
surface Hall response. Separate surface and
bulk mobility-gap closures were established for static disordered
axion insulators~\cite{Grindall2025}. The disordered study of the gapped surface Hall pump and 
bulk--boundary correspondence for axion pumping in the mobility-gap regime is therefore an
interesting direction for future work. Our real-space surface-resolved
relative Chern number can be used to probe the disordered surface phenomena and access the 
mobility-gap regime.

\begin{acknowledgments}
We thank Emil Prodan and David Vanderbilt for useful discussions.
\end{acknowledgments}

\appendix

\section{Geometric Transport and the Relative Boundary Class}
\label{app:geometric-boundary}

\subsection{Kato Geometric Transport and Monodromy}
\label{app:kato-geometric-transport}

Let $\widehat{\boldsymbol H}(\tau)$ be the smooth, periodic half-space
Hamiltonian of the coupled systems~$A$ and~$B$, with an open
physical interface gap at $E_F$, and let
\begin{equation}
 \widehat{\boldsymbol q}(\tau)
 =\chi_{(-\infty,E_F)}(\widehat{\boldsymbol H}(\tau))
\end{equation}
be its smooth loop of Fermi projections, with
$\widehat{\boldsymbol q}(1)=\widehat{\boldsymbol q}(0)
=\widehat{\boldsymbol q}_0$. Kato transport is the unitary solution
of~\cite{LeungProdan2020,ProdanSchulzBaldes,Kato1950}
\begin{equation}
 \partial_\tau\widehat{\boldsymbol U}(\tau)
 =
 [\partial_\tau\widehat{\boldsymbol q}(\tau),
  \widehat{\boldsymbol q}(\tau)]
 \widehat{\boldsymbol U}(\tau),
 \qquad
 \widehat{\boldsymbol U}(0)=\mathbf{1},
 \label{eq:geometric-evolution}
\end{equation}
where $\widehat{\boldsymbol U}(\tau)$ is unitary and
intertwines the Fermi projections,
\begin{equation}
 \widehat{\boldsymbol U}(\tau)
 \widehat{\boldsymbol q}_0
 \widehat{\boldsymbol U}(\tau)^\dagger
 =\widehat{\boldsymbol q}(\tau).
 \label{eq:geometric-intertwining}
\end{equation}
It provides the canonical geometric transport of the occupied
subspace.

Let
\begin{equation}
 \widehat{\boldsymbol w}(\tau)
 =\widehat{\boldsymbol U}(\tau)\widehat{\boldsymbol q}_0,
 \label{eq:kato-monodromy}
\end{equation}
it is a partial isometry satisfying
\begin{equation}
 \begin{aligned}
 \widehat{\boldsymbol w}(\tau)
 &=\widehat{\boldsymbol w}(\tau)\widehat{\boldsymbol q}_0
 =\widehat{\boldsymbol q}(\tau)\widehat{\boldsymbol w}(\tau),\\
 \widehat{\boldsymbol w}(\tau)^\dagger
 \widehat{\boldsymbol w}(\tau)
 &=\widehat{\boldsymbol q}_0,
 \qquad
 \widehat{\boldsymbol w}(\tau)
 \widehat{\boldsymbol w}(\tau)^\dagger
 =\widehat{\boldsymbol q}(\tau).
 \end{aligned}
 \label{eq:monodromy-identities}
\end{equation}
Because $\widehat{\boldsymbol q}(1)=\widehat{\boldsymbol q}_0$,
$\widehat{\boldsymbol w}(1)=\widehat{\boldsymbol U}(1)\widehat{\boldsymbol q}_0$ is the monodromy on the occupied
subspace, and
\begin{equation}
 \widehat{\boldsymbol{\mathcal U}}
 =\widehat{\boldsymbol w}(1) -\widehat{\boldsymbol q}_0 +\mathbf{1}
 \label{eq:monodromy-unitary}
\end{equation}
is unitary~\cite{ProdanSchulzBaldes}. The monodromy may act
nontrivially within the returning occupied subspace. For the initial
preparation with insulator~$A$ half-filled and insulator~$B$ empty,
the initial occupied projection is
\begin{equation}
   \widehat{\boldsymbol Q}=\widehat{\boldsymbol q}_0\boldsymbol e,
\end{equation}
where $\boldsymbol e=\operatorname{diag}(1,0)$ and the final transported projection is
\begin{equation}
 \widehat{\boldsymbol P}
 =\widehat{\boldsymbol U}(1)\widehat{\boldsymbol Q}
 \widehat{\boldsymbol U}(1)^\dagger.
 \label{eq:app-kato-transported-projection}
\end{equation}
Thus $\widehat{\boldsymbol P}$ may differ from
$\widehat{\boldsymbol Q}$ even though the full Fermi projection is
cyclic~\cite{LeungProdan2020}. In the following subsection, we show
that this difference $\widehat{\boldsymbol P}-\widehat{\boldsymbol Q}$ is
boundary localized, so the pair defines the relative boundary class 
$[\widehat{\boldsymbol P}:\widehat{\boldsymbol Q}]$.

\subsection{Boundary Localization of the Relative Projection Pair}

To define the relative boundary class $[\widehat{\boldsymbol P}:\widehat{\boldsymbol Q}]$, 
we show that the final and initial projections of the coupled pump system differ only near the physical
boundary. Let $\Omega$
be a compact disorder space with an ergodic $\mathbb Z^3$ action $T$, and the magnetic bulk algebra
\begin{equation}
 {\mathcal A}_3=C(\Omega)\rtimes_{T,\Phi}\mathbb Z^3
 \label{eq:magnetic-bulk-algebra}
\end{equation}
is defined for disorder and arbitrary magnetic flux $\varphi$, with
$\Phi_{12}=2\pi\varphi$~\cite{ProdanSchulzBaldes,LeungProdan2020}. 
Truncation in the normal direction yields the half-space algebra $\widehat{\mathcal A}_3$ 
and boundary ideal
$\mathcal J\simeq
\mathcal K(\ell^2(\mathbb N))\otimes\mathcal A_2$, where
$\mathcal A_2=C(\Omega)\rtimes_{T|_{\mathbb Z^2},\Phi}\mathbb Z^2$.
For the doubled system, let
$\mathcal B=M_2(\mathcal A_3)$,
$\widehat{\mathcal B}=M_2(\widehat{\mathcal A}_3)$, and
$J=M_2(\mathcal J)$.  These algebras form the half-space
Toeplitz extension
\begin{equation}
 0\longrightarrow J
 \longrightarrow\widehat{\mathcal B}
 \xrightarrow{\mathrm{ev}}\mathcal B
 \longrightarrow0,
 \label{eq:doubled-toeplitz-extension}
\end{equation}
where $\mathrm{ev}$ removes the boundary and returns the bulk image,
and $J=\ker(\mathrm{ev})$ contains boundary-localized operators.
Consequently, two half-space projections ${\boldsymbol P}$ and ${\boldsymbol Q}$ with the same bulk
image satisfy ${\boldsymbol P}-{\boldsymbol Q}\in J$ and define a K-theoretic relative class
$[{\boldsymbol P}:{\boldsymbol Q}] \in K_0(J)$ through the standard projection-pair
construction~\cite{ProdanSchulzBaldes,WeggeOlsen,Blackadar}.

For the coupled family $\widehat{\boldsymbol H}(\tau)$ above, the
surface-to-surface coupling belongs to $J$, so
$\mathrm{ev}(\widehat{\boldsymbol H}(\tau))
=\operatorname{diag}(H_A(\tau),H_B(\tau))$.
Using the Kato monodromy defined in
Eq.~\eqref{eq:kato-monodromy}, using
$\widehat{\boldsymbol Q}=\widehat{\boldsymbol q}_0\boldsymbol e$ and
$\widehat{\boldsymbol P}=\widehat{\boldsymbol w}(1)\widehat{\boldsymbol Q}\widehat{\boldsymbol w}(1)^\dagger$, 
we have
\begin{equation}
 \widetilde{\boldsymbol\Pi}_\Delta=\widehat{\boldsymbol P}-\widehat{\boldsymbol Q},
 \label{eq:relative-difference}
\end{equation}
where $\widetilde{\boldsymbol\Pi}_\Delta$ is the difference of the projections,
not itself a projection.  It remains to show that
$\widehat{\boldsymbol P}$ and $\widehat{\boldsymbol Q}$ have the same
bulk image.

Since $\mathrm{ev}(\widehat{\boldsymbol q}(\tau))$ is block diagonal, 
its Kato transport does not mix systems~$A$
and~$B$ in the bulk. Together with
$\widehat{\boldsymbol q}(1)=\widehat{\boldsymbol q}_0$, this gives
\begin{align}
 \mathrm{ev}(\widehat{\boldsymbol P})
 &=\mathrm{ev}(\widehat{\boldsymbol Q}),
 \label{eq:equal-bulk-images}\\
 \widehat{\boldsymbol P}-\widehat{\boldsymbol Q}
 &\in J.
 \label{eq:relative-boundary-localization}
\end{align}
The final and
initial projections therefore define the relative class
$[\widehat{\boldsymbol P}:\widehat{\boldsymbol Q}] \in K_0(J)$.
The unitary $\widehat{\boldsymbol{\mathcal U}}$ in
Eq.~\eqref{eq:monodromy-unitary} satisfies
\begin{align}
 \widehat{\boldsymbol\Pi}
 &:=\widehat{\boldsymbol{\mathcal U}}
   \boldsymbol e\widehat{\boldsymbol{\mathcal U}}^\dagger  \nonumber\\
 &=\widehat{\boldsymbol w}(1)(\widehat{\boldsymbol q}_0\boldsymbol e)\widehat{\boldsymbol w}(1)^\dagger
 -\widehat{\boldsymbol q}_0\boldsymbol e +\boldsymbol e \nonumber\\
 &=\boldsymbol e+\widetilde{\boldsymbol\Pi}_\Delta,
\end{align}
and the equivalence of the relative projection classes~\cite{WeggeOlsen,Blackadar,LeungProdan2020}
\begin{equation}
 [\widehat{\boldsymbol P}:\widehat{\boldsymbol Q}]
 =[\widehat{\boldsymbol\Pi}:\boldsymbol e]\in K_0(J).
 \label{eq:relative-boundary-class}
\end{equation}

\section{Numerical Implementation and Convergence}
\label{app:numerical}

\subsection{KPM Projection and DOS Gaps}
\label{app:kpm-implementation}

The core calculations of this paper use lattice size $L=80$ and
$N_z^{\mathrm{tot}}=12$ normal cells for the doubled Hamiltonian model
($N_z=6$ per slab).  Instead of diagonalization, we
approximate each Fermi projection using
KPM~\cite{Weisse2006KPM},
\begin{equation}
 \widehat{\boldsymbol q}_M(\tau)
 =
 \sum_{n=0}^{M}\mu_ng_n
 T_n\!\left(\widehat{\boldsymbol H}_{\mathrm{sc}}(\tau)\right).
 \label{eq:kpm-projector}
\end{equation}
Here $T_n$ are Chebyshev polynomials, $\mu_n$ are the expansion
coefficients of the Fermi step function, $g_n$ are Jackson damping
factors, and $\widehat{\boldsymbol H}_{\mathrm{sc}}$ is the Hamiltonian
rescaled to $[-1,1]$.  The energy resolution is
$\delta E\simeq\pi a/(M+2)$, with $a$ denoting the corresponding spectral
half-width. The projection calculations in this paper use $M=512$ unless specified
otherwise.

The KPM DOS gap estimate is given by~\cite{Weisse2006KPM},
\begin{equation}
\rho(E,\tau)
=
\frac{1}{N}\sum_{i=1}^{N}
\langle i|\delta(E-\widehat{\boldsymbol H}(\tau))|i\rangle,
\end{equation}
where the sum runs over the $N$ orbitals. We
define the finite-resolution gap radius and its cycle minimum by
\begin{align}
 r(\tau)
 &=
 \inf\!\left\{
 |E-E_F|:
 \rho(E,\tau)
 \geq\rho_c
 \right\},\nonumber\\
 g
 &=
 \min_{\tau_j}r(\tau_j),
 \label{eq:kpm-gap}
\end{align}
where $\rho_c$ is set by the clean in-gap stochastic-DOS background. The KPM gap
calculations use $M_{\mathrm{DOS}}=512$ and 8 random-phase probes.

\begin{figure}[!t]
\centering
\includegraphics[width=\columnwidth]{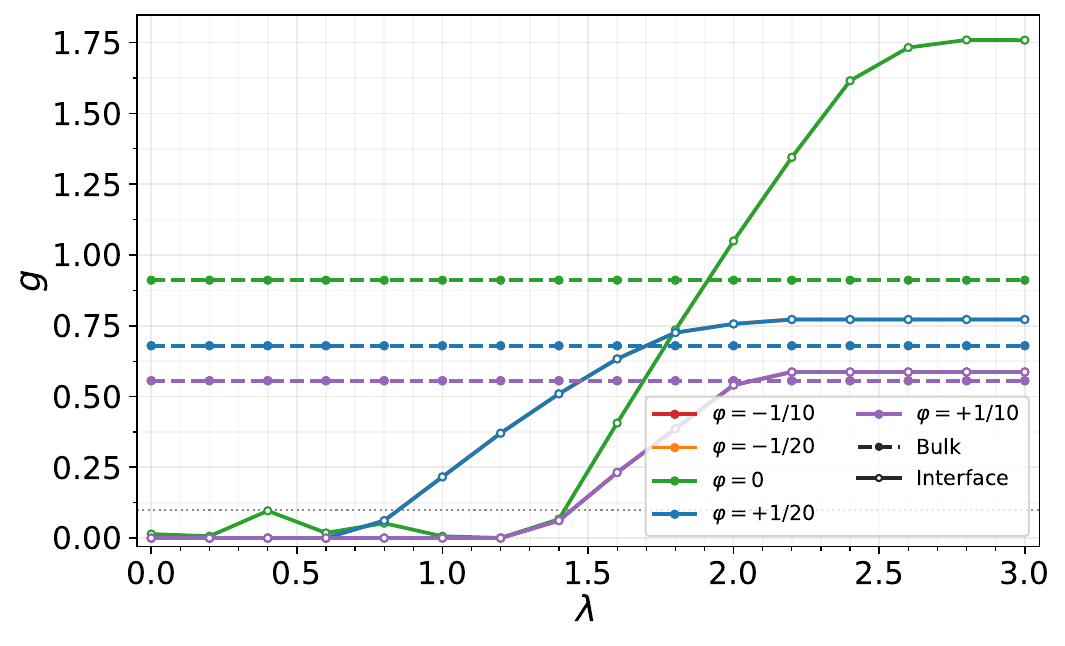}
\caption{\label{fig:kpm-gap}
Cycle-minimum bulk and physical interface gaps versus
$\lambda$ for $M_{\mathrm{DOS}}=512$. All KPM DOS results for $L=80$
use $\varphi=-1/10,-1/20,0,+1/20,+1/10$. 
Dashed curves with filled markers show $g_{\mathrm{bulk}}$; solid
curves with open markers show $g_{\mathrm{int}}$.}
\end{figure}

For the bulk-gap calculation, we evaluate the DOS of the axion-pump
model in Eq.~\eqref{eq:bilayer-hamiltonian} with periodic
boundary conditions. For the physical-interface calculation, we
evaluate the local DOS of the coupled open-$z$ slab in
Eq.~\eqref{eq:doubled-hamiltonian} over the outermost $d=3$ cells of
each slab. We denote the resulting gap diagnostics by
$g_{\mathrm{bulk}}$ and $g_{\mathrm{int}}$, respectively. Their common KPM resolution is
$\delta E\simeq\pi a/(M_{\mathrm{DOS}}+2)\simeq0.061$ for the shared
spectral interval, and we estimate operational gap closure from the
crossing $g\simeq0.1$.
Figure~\ref{fig:kpm-gap} shows $g_{\mathrm{bulk}}$ and
$g_{\mathrm{int}}$ versus $\lambda$. The $\varphi=0$ flux interface gap is estimated
using a clean $k$-space calculation ($k=30$) and shows the gap opening at $\lambda\simeq1.6$, 
while the rest come from KPM DOS gap calculations.

\subsection{Implementation of the Surface-Resolved Relative Chern Number}
\label{app:finite-chern-number}

Using the KPM projections, we implement the real-space
surface-resolved relative Chern number
[Eq.~\eqref{eq:kato-surface-chern}] on two truncated slabs
with $N_z$ normal cells and a finite $L\times L$ tangential lattice
with periodic boundary conditions and computed using
$N_\tau=24$ pump slices. On the finite lattice, the
commutators $[X_j,P]$ are implemented with the finite-volume approximate
derivations of Ref.~\cite{ProdanComputationalNCG}. For a projection $P$, we use
\begin{equation}
 D_j^{(Q)}P
 =L\sum_{m=-Q}^{Q}c_m
 e^{-im\Delta_jX_j}P\,e^{im\Delta_jX_j},
\end{equation}
where $\Delta_j=2\pi/L$, and $c_m=-c_{-m}$ are chosen so that
$D_j^{(Q)}P\to2\pi i[P,X_j]$ with error $O(\Delta_j^{2Q})$.

With $\chi^{(d)}$ projecting onto the top $d$ normal cells,
the finite-lattice implementation of
Eq.~\eqref{eq:finite-window-chern} is
\begin{equation}
 \widetilde{\mathrm{Ch}}_{1}^{(L,d)}
 =
 \frac{i}{2\pi L^2}
 \operatorname{Tr}\!\left(
 \chi^{(d)}
 \widehat{\boldsymbol\Pi}
 [D_1^{(Q)}\widetilde{\boldsymbol\Pi}_\Delta,
  D_2^{(Q)}\widetilde{\boldsymbol\Pi}_\Delta]
 \right),
 \label{eq:surface-chern-lattice}
\end{equation}
where the factor $i/(2\pi L^2)$ follows from the normalization
$D_j^{(Q)}P\to2\pi i[P,X_j]$.
System-resolved contributions $\widetilde{\mathrm{Ch}}_{1,A}$ and 
$\widetilde{\mathrm{Ch}}_{1,B}$ are obtained by replacing
$\chi^{(d)}$ with $\chi_s^{(d)}$, $s=A,B$.  The trace is
estimated stochastically using independent random-phase vectors,
$\operatorname{Tr}(A)\simeq
R^{-1}\sum_{r=1}^{R}\langle r|A|r\rangle$,
with $R=8$ stochastic probes~\cite{Hutchinson1989,Weisse2006KPM}. For a
sufficiently localized surface operator, normalization by the surface
area yields a standard error expected to scale as
$O[(RL^2)^{-1/2}]$.

\subsection{Convergence of the Surface-Resolved Relative Chern Number and Relative
Chern Polarization}
\label{app:surface-chern-convergence}

\begin{figure}[!t]
      \centering
      \includegraphics[width=0.95\columnwidth]{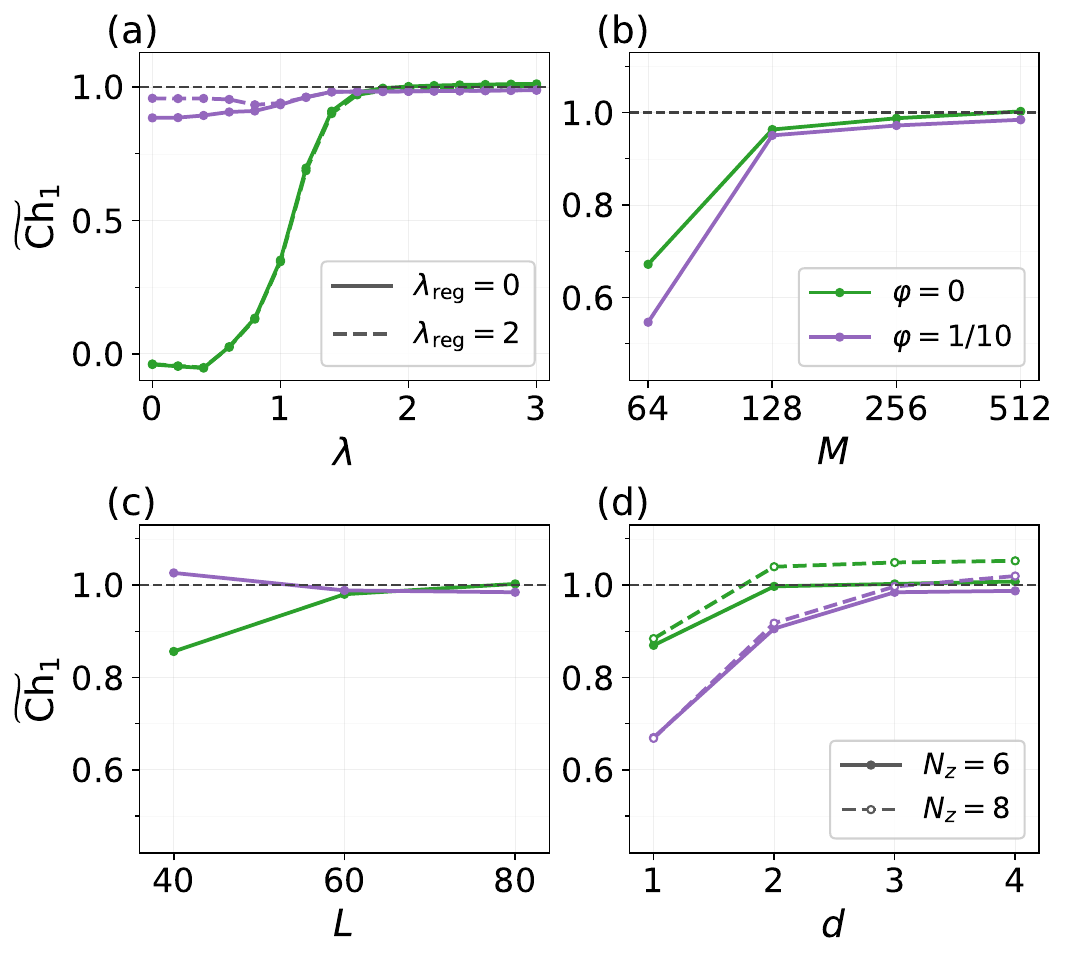}
      \caption{\label{fig:surface-chern-convergence}
      Convergence of the surface-resolved relative Chern number
      $\widetilde{\mathrm{Ch}}_{1}$ at $\varphi=0$ and $1/10$.
      Panel~(a) compares
      $\lambda_{\mathrm{reg}}=0$ (solid) and $2$ (dashed).
      The remaining panels test KPM order $M$, tangential size $L$,
      and surface-window depth $d$ for $N_z=6$ and $8$.}
\end{figure}

\begin{figure}[!t]
      \centering
      \includegraphics[width=0.95\columnwidth]{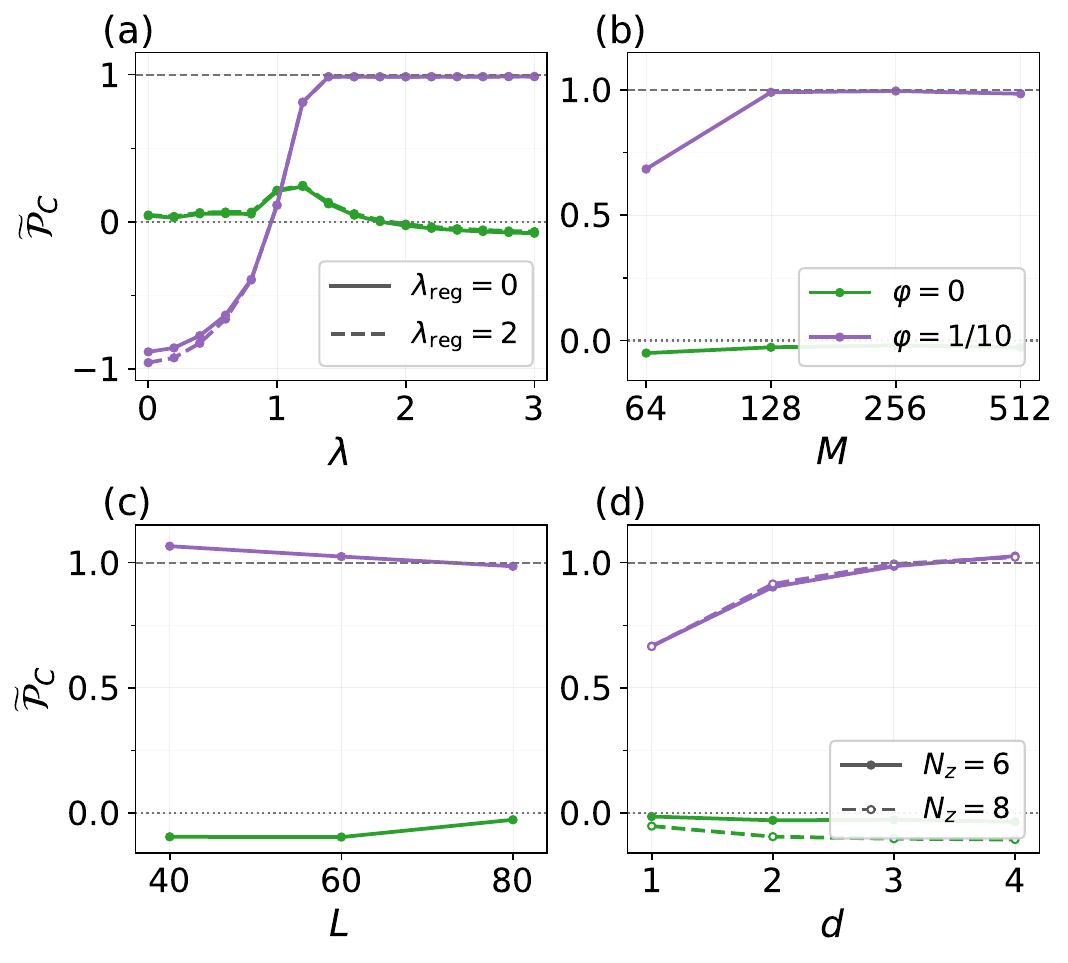}
      \caption{\label{fig:relative-chern-polarization-convergence}
      Convergence of $\widetilde{\mathcal P}_C$ at $\varphi=0$ and $1/10$.
      Panel~(a) compares
      $\lambda_{\mathrm{reg}}=0$ (solid) and $2$ (dashed).
      The remaining panels test KPM order $M$, tangential size $L$,
      and surface-window depth $d$ for $N_z=6$ and $8$.}
\end{figure}

Convergence checks for $\widetilde{\mathrm{Ch}}_{1}$ and
$\widetilde{\mathcal P}_C$ at $\varphi=0$ and $1/10$ are shown in
Figs.~\ref{fig:surface-chern-convergence} and
\ref{fig:relative-chern-polarization-convergence}, respectively. 
The regulator coupling
$\lambda_{\mathrm{reg}}=2$ gaps
remote truncation-surface states, and Figs.~\ref{fig:surface-chern-convergence}~(a) and
\ref{fig:relative-chern-polarization-convergence}~(a) confirm that
both $\widetilde{\mathrm{Ch}}_{1}$ and $\widetilde{\mathcal P}_C$ 
are insensitive to the remote boundary at $\lambda_{\mathrm{reg}}=0$ for 
our slab calculations. Panels~(b)--(d)
use the coupling $\lambda=2$. The results show the convergence of $\widetilde{\mathrm{Ch}}_{1}$ and
$\widetilde{\mathcal P}_C$ using $L=80$, $N_z=6$, $N_\tau=24$, $M=512$, and surface depth
$d=3$.

\end{document}